\documentclass[a4paper,11pt]{article}
\pdfoutput=1
\usepackage{jheppub}
\usepackage{graphicx}
\usepackage{amsmath}
\usepackage{amsfonts}
\usepackage{mathrsfs}
\usepackage{amssymb}
\usepackage{slashed}
\usepackage{bm}
\usepackage{empheq}
\usepackage[super]{nth}
\usepackage{color}
\def\sss{\scriptscriptstyle}

\def\Eq#1{Eq.~\eqref{#1}}

\def\CC{\mathcal{C}}

\def\Qmax{\mathcal{Q}_{\mathrm{max}}}
\def\lra{\leftrightarrow}

\def\onetwo{{1\lra2}}
\def\twotwo{{2\lra2}}

\def\Qmax{Q_{\mathrm{max}}}

\def\ncs{N_{\mathrm c}}

\newcommand{\Tint}[1]{{\hbox{$\sum$}\!\!\!\!\!\!\!\int\,}_{\!\!\!\!\raise-0.9ex\hbox{$\scriptstyle{#1}$}}}

\def \als {\alpha_{\mathrm{s}}}
\def\gs{g_{\mathrm{s}}}

\def\md {m_{\sss D}}
\def\mD{\md}

\def\st{\begin{equation}}
\def\stp{\end{equation}}

\title{Leading-order flavor diffusion for hot and dense QCD}
\author[1]{Isabella Danhoni,}
\author[2]{Guy D. Moore}

\affiliation[1]{Illinois Center for Advanced Studies of the Universe, Department of Physics, University of Illinois at Urbana-Champaign, Urbana, IL 61801, USA}
\affiliation[2]{Institut f\"ur Kernphysik, Technische Universit\"at Darmstadt, Schlossgartenstra{\ss}e 2, 64289 Darmstadt, Germany}

\emailAdd{idanhoni@illinois.edu}
\emailAdd{guy\_david.moore@tu-darmstadt.de}

\abstract{Intermediate-energy heavy ion collisions and merging neutron stars may explore the Quark-Gluon Plasma in a regime where baryon chemical potentials are large.
 Here, we extend the leading order weak-coupling diffusion calculations of QCD to finite $\mu$, and study how flavor diffusion changes in a system with increasing density, including the matrix form of the diffusion coefficient in such systems.

}

\keywords{Quark-Gluon Plasma, QCD, Diffusion, Chemical Potential}
\date{\today}
\begin{document}

\maketitle

%%%%%%%%%%%%%%%%%%%%%%%%%%%%%%%%%%%%%%%%%%%%%%%%%%%%%%%%%%%%%%%%%%%%%%%%%%%%%%%%%%%%%%%%%%%%%%%%%%%%%%%%%%%%%%%%%%%%%%%%%%%%%%%%%%%%%%%%%%%%%%%%%%%%%%%%%%%%%%%%%%%%%%%%%%%%%%%%%%%
\section{Introduction}
\label{Sec:introduction}
%%%%%%%%%%%%%%%%%%%%%%%%%%%%%%%%%%%%%%%%%%%%%%%%%%%%%%%%%%%%%%%%%%%%%%%%%%%%%%%%%%%%%%%%%%%%%%%%%%%%%%%%%%%%%%%%%%%%%%%%%%%%%%%%%%%%%%%%%%%%%%%%%%%%%%%%%%%%%%%%%%%%%%%%%%%%%%%%%%%

The deconfined phase of hot and dense QCD is known as the quark-gluon plasma (QGP).
It proves to be an excellent fluid, equilibrating rapidly; in central, high-energy collisions of heavy nuclei it gets close to equilibrium and is well described by viscous hydrodynamics with a surprisingly small viscosity
\cite{PHENIX:2004vcz,STAR:2005gfr,ALICE:2010suc}
\cite{Heinz:2013th,Luzum:2013yya,JETSCAPE:2020mzn}.
Furthermore, by exploring centrality, system size, and collision energy, it is possible to explore smaller and less dense systems to systematically explore systems over a range of closeness to equilibrium.
This has driven interest in a first-principles understanding of the transport coefficients within QCD as a function of temperature and density.
The largest focus has been on the shear and bulk viscosities, which is appropriate because they play the most important role in correcting ideal hydrodynamics and predicting bulk flow observables.
In particular, for very high energy collisions, one expects that the net charge density of the initial state will be extremely small at almost all space-time points, which makes charge-diffusion dissipative effects very difficult to observe~\cite{Monnai:2012jc}.
As a result, relatively little is known about their impact on hydrodynamic observables.

However, lower-energy collisions produce a quark-gluon plasma with a substantial net baryon density, such that the baryon chemical potential $\mu_B$ is several times higher than the temperature. For these collisions, such as RHIC-BES ~\cite{STAR:2014egu}, HADES~\cite{HADES:2019auv} and CBM at
FAIR~\cite{Friese:2006dj}, diffusion is expected to play a significantly more prominent role, and a consistent theoretical description of the medium requires transport coefficients that depend on multiple chemical potentials.
In a theory analogous to QCD, strongly-coupled $\mathcal{N}=4$ SYM theory, such diffusion has been computed both for heavy quarks
\cite{Herzog:2006gh,Casalderrey-Solana:2006fio}
and for light quarks with vanishing
\cite{Policastro:2002se} and with large \cite{Kontoudi:2012mu} chemical potentials.
But in QCD, the most detailed studies
\cite{Arnold:2000dr,Arnold:2003zc}
are only for the case of small chemical potentials,
while treatments at general chemical potentials
have only been carried out using simplified collision kernels
\cite{Fotakis:2019nbq,Greif:2017byw,Rose:2020sjv}.
Also note that lattice QCD fails in this regime due to the sign problem, and is not available as an alternative nonperturbative tool.
This is unfortunate, because the study of this regime is particularly important for mapping the high-density region of the QCD phase diagram and for the search for the QCD critical point, which is expected to occur at low temperatures and high baryon densities.
In this context, transport coefficients are of special interest, as critical scaling behavior may leave observable imprints on particle spectra and collective flow~\cite{Heinz:2013th,Gale:2013da,Stephanov:2004wx,Stephanov:2008qz}.

In recent years,  new developments in relativistic hydrodynamics simulations have made it possible to investigate the effects of diffusion \cite{Pala:2025qoa,Monnai:2026fkp}.
As simulations become increasingly precise and sensitive to fluctuations, it is essential to develop a complementary theoretical framework capable of reliably predicting the behavior of transport coefficients in these extreme, out-of-equilibrium conditions. 
In this context, first-principles calculations are of particular importance to guide a sensible implementation of those dissipative currents and predict the correct effects on the observables.

It is somewhat naive to treat the achievable temperatures and densities in this lower energy collisions using perturbative QCD.
However, we robustly know that this is the right treatment in the limit of high $\mu_B,T$, and we hope that new lessons about the behavior of the system in this regime will at least be qualitatively relevant at the highest physically achievable $(\mu,T)$ combinations.
They can also serve as boundary conditions for phenomenological studies. 
Furthermore, certain dimensionless ratios, such as ratios of different diffusion coefficients, are often much more robust than the individual values.
There are also indications \cite{Danhoni:2024kgi} that the convergence of perturbation theory is not as bad in the $\mu \gg T$ regime as it is at vanishing $\mu$.
Therefore we feel that it is well motivated to extend existing studies of the diffusion coefficient of light quark species
\cite{Arnold:2000dr,Arnold:2003zc,Ghiglieri:2018dib} to high chemical potentials, similarly to what we recently did with shear viscosity \cite{Danhoni:2024kgi}.
With this in mind, we will investigate quark number diffusion within perturbative QCD in the presence of light-quark chemical potentials for three scenarios: all quarks with the same chemical potential, which would correspond to baryon number diffusion, and the varying the chemical potentials to study also strangeness and charge diffusion.

We start in the next section by summarizing the hydrodynamics of flavor diffusion in the case of nonvanishing conserved-number densities,
emphasizing the role of fluid acceleration and how both susceptibilities and diffusion coefficients must be viewed as matrices in this case.
We review flavor diffusion within kinetic theory in the following section, Sec.~\ref{Sec:kinetic_theory}.
The relevant scattering processes are summarized in Sec.~\ref{sec:LOcollision}.
Application to flavor diffusion at finite $\mu$ is complicated by the presence of a zero-mode in the collision operator, as discussed in Subsec.~\ref{Subsec:zero_modes}.
Next, we present results for a few specific, physically relevant situations in Sec.~\ref{sec:results}, and end with a discussion and summary.

%%%%%%%%%%%%%%%%%%%%%%%%%%%%%%%%%%%%%%%%%%%%%%%%%%%%%%%%%%%%%%%%%%%%%%%%%%%%%%%%%%%%%%%%%%%%%%%%%%%%%%%%%%%%%%%%%%%%%%%%%%%%%%%%%%%%%%%%%%%%%%%%%%%%%%%%%%%%%%%%%%%%%%%%%%%%%%
\section{Hydrodynamics at Finite Particle Density }
\label{Sec:hydro}
%%%%%%%%%%%%%%%%%%%%%%%%%%%%%%%%%%%%%%%%%%%%%%%%%%%%%%%%%%%%%%%%%%%%%%%%%%%%%%%%%%%%%%%%%%%%%%%%%%%%%%%%%%%%%%%%%%%%%%%%%%%%%%%%%%%%%%%%%%%%%%%%%%%%%%%%%%%%%%%%%%%%%%%%%%%%%%

This section is a review of the relativistic hydrodynamics of systems with multiple nonvanishing conserved number densities.
Nothing in it is new, or intended to be new, but we need to review it to make the paper more self-contained, and because the issue of the matrix form of susceptibilities and diffusion coefficients, and the role of heat conduction, need to be reviewed to explain our later calculations.
For recent, readable reviews of relativistic hydrodynamics, see for instance Refs.~\cite{Jaiswal:2016hex,Teaney:2009qa,Schafer:2009dj}.
%For a textbook treatment see Ref.~\cite{Landau1987Fluid}.

\subsection{Conservation laws and definitions}
\label{subsec:conserv}

In the absence of weak interactions, the conserved quantities in a quark-gluon plasma are the energy, the momentum, and the conserved numbers of each quark species $u,d,s$ (we will neglect heavy quarks here and will also not consider the creation of photons or leptons).
Therefore, the rest-frame thermodynamics are determined by an equation of state $P=P(\varepsilon,n_f)$ with $P$ the pressure, $\varepsilon$ the energy density, and $n_f$ the conserved quark-number densities with $f=u,d,s$.
The pressure can equivalently be written in terms of the thermodynamical dual variables $P(T,\mu_f)$ (temperature $T$ and quark chemical potentials $\mu_f$).
The conserved currents are $T^{\mu\nu}$ the stress-energy tensor and $J^\mu_f$ the quark-number currents, and their conservation laws are
\begin{align}
\label{Tconserv}
    \partial_\nu T^{\mu\nu} & = 0
    \\
\label{Jconserv}
    \partial_\mu J^\mu_f & = 0.
\end{align}
In equilibrium, with rest-frame 4-vector $u^\mu$ satisfying%
\footnote{We write the metric as $g_{\mu\nu}$ and use the $[\,-\,+\,+\,+\,]$ metric convention \label{footconvention}}
$u_\mu u^\mu = -1$, these are given by
\begin{align}
\label{Tideal}
    T_{\mathrm{ideal}}^{\mu\nu} & = (\varepsilon + P) u^\mu u^\nu + P g^{\mu\nu} \,,
    \\
\label{Jideal}
    J_{f,\mathrm{ideal}}^\mu & = n_f u^\mu,
\end{align}
where 
\begin{equation}
\label{ndensity}
n_f = \frac{\partial P(T,\mu)}{\partial \mu_f}
\end{equation}
is the number density in species $f$ and 
\begin{equation}
\label{edensity}
\varepsilon = \frac{T \partial P}{\partial T} - P + \sum_f \mu_f n_f
\end{equation}
is the energy density, each in the rest frame.
Away from equilibrium, 
\begin{align}
\label{Tnoneq}
    T^{\mu\nu} & = T^{\mu\nu}_{\mathrm{ideal}} + \pi^{\mu\nu} \,, \\
\label{Jnoneq}
    J^\mu_f & = J^{\mu}_{f,\mathrm{ideal}} + n^\mu_f .
\end{align}
To make the definitions of $n_f,\varepsilon,u^\mu$ unique, we choose the Landau-Lifshitz ``frame'' in which
\begin{equation} 
\label{LandauLifshitz}
u_\mu T^{\mu\nu} = \varepsilon u^\nu \quad \mbox{and} \quad
n_f = -J^\mu_f u_\mu ,
\end{equation}
that is, $n_f$ is the charge density in the local rest frame,
the rest frame is defined in terms of $u^\mu$ the timelike eigenvector of the full stress tensor normalized such that $u_\mu u^\mu = -1$, and $\varepsilon$ is its eigenvalue.
This ensures that \Eq{Tideal} and \Eq{Jideal} are satisfied.

With these conventions, $u_\mu n^\mu_f = 0$ and $u_\mu \pi^{\mu\nu} = 0$ indicating that both the non-ideal current and non-ideal stress tensor are purely spatial in the local rest frame.
$\pi^{\mu\nu}$ is determined by the shear and bulk viscosities, which we will not discuss further.
This definition precludes terms which could be interpreted as thermal conductivity.
Instead, there is a matrix of current-response coefficients defined by the relation
\begin{equation}
    \label{Def:D}
    J^\mu_f - J^\mu_{f,\mathrm{ideal}} = - \kappa_{ff'}
    (g^{\mu\nu} + u^\mu u^\nu) \partial_\nu \left( \frac{\mu_{f'}}{T} \right),
\end{equation}
which should hold to linear order in gradients.
Here $g^{\mu\nu} + u^\mu u^\nu$ is a projector to the local rest frame: $u_\mu ( g^{\mu\nu} + u^\mu u^\nu) = 0$.
We have also used Einstein summation convention on repeated flavor indices $f'$.

\subsection{Temperature gradients and acceleration}

In the case of nonzero particle-number densities, it is important to distinguish between \textsl{particle flow in the local rest frame} $J^\mu - n u^\mu$ and \textsl{changes to the local rest frame}.
At the ideal-hydrodynamical level, $\partial_\mu T^{\mu\nu} = 0$ implies, in the local rest frame, that
\begin{align}
\label{accel1}
    \partial_t \vec u & = - \frac{1}{\varepsilon+P} \vec\nabla P
    \nonumber \\ & 
    = - \frac{1}{\varepsilon+P} \left( \frac{\partial P}{\partial T} \vec\nabla T + \sum_f \frac{\partial P}{\partial \mu_f} \vec\nabla \mu_f \right)
    \nonumber \\ &
    = - \frac{1}{\varepsilon+P} \left( S \vec\nabla T
    + \sum_f n_f \vec\nabla \mu_f \right).
\end{align}
When expanding about small chemical potentials and small number densities, a system with uniform temperature does not experience acceleration.
Therefore it was not necessary in previous kinetic-theory treatments \cite{Arnold:2000dr,Arnold:2003zc,Ghiglieri:2018dgf} to consider either space-varying temperature or acceleration.%
\footnote{Refs.~\cite{Greif:2017byw,Fotakis:2019nbq,Rose:2020sjv} consider diffusion in the presence of nonzero number density and correctly note the matrix nature of $\kappa_{ff'}$, but because they make a relaxation time approximation which ignores momentum conservation, they do not identify the importance of system acceleration.}
But for the current work, where we are interested in rather large chemical potentials and number densities, space-varying chemical potentials generically either lead to fluid acceleration or require a compensating variation in the system temperature.
Later we will need to take this into account when we identify the rest-frame particle flux in a kinetic description of the QGP.

\subsection{Diffusion coefficient, basis dependence}

The matrix of current-response coefficients $\kappa_{ff'}$ describes diffusion processes, but it is not the only, or even the most common, notation encountered.
One sometimes introduces the diffusion coefficient matrix
\begin{align}
\label{DefD}
    D_{ff'} & \equiv T^{-1} \kappa_{ff''} \Xi^{-1}_{f''f'} \,, \\
   \mbox{where}\; \Xi_{ff'} & \equiv \frac{\partial n_f}{\partial \mu_{f'}} = \frac{\partial^2 P}{\partial \mu_f \partial \mu_{f'}}.
\label{DefXi}
\end{align}
Here $\Xi_{ff'}$ is the charge susceptibility matrix.
Under this definition, in the absence of temperature gradients, one has
\begin{align}
    J^\mu_f - J^\mu_{f,\mathrm{ideal}} & = - D_{ff'} (g^{\mu\nu} + u^\mu u^\nu) \partial_\nu n_{f'}
    & \mbox{when}\; (g^{\mu\nu} - u^\mu u^\nu) \partial_\nu T & = 0.
\end{align}
However, in the presence of temperature gradients, because $\kappa_{ff'}$ is defined in terms of the gradient of $\mu/T$ and not of $\mu$, this becomes somewhat more cumbersome:
\begin{align}
\label{Jshifted}
    J^\mu_f - J^\mu_{f,\mathrm{ideal}} & = - D_{ff'} (g^{\mu\nu} + u^\mu u^\nu)
    \left( \partial_\nu n_{f'} - 
    \left[ \sum_{f''}  \frac{\mu_{f''}}{T} \frac{\partial n_{f'}}{\partial \mu_{f''}} \right] \partial_\nu T \right).
\end{align}
The latter is a correction which removes that part of $\partial_\nu n_{f'}$ which is to be expected based on the space-variation of the temperature.

So far we have expressed everything in terms of the basis of individual quark numbers $f=(u,d,s)$.
One often encounters alternative bases, such as the $B,Q,S$ (baryon-number, charge, strangeness) basis or $B,I,S$ (baryon-number, isospin, strangeness) basis.
In some cases it is also more natural to work in such a basis; for instance, as we will see, the current-response and diffusion matrices may be automatically diagonal in a particular basis based on symmetry.
Therefore, for completeness, we show how to carry out a basis change.
Consider a new basis for the charges
\begin{align}
\label{defbasischange}
    \tilde{q}_a & = U_{af} q_f & \tilde{n}_a & = U_{af} n_f .
\end{align}
For instance, to go from $(u,d,s)$ to $(B,Q,S)$ we use the transformation matrix
\begin{align}
    \label{BQSbasis}
    \left[ \begin{array}{c}
         B \\ Q \\ S \\
    \end{array}\right] & = \left[ \begin{array}{ccc}
        1/3 & 1/3 & 1/3 \\ 2e/3 & -e/3 & -e/3 \\ 0 & 0 & -1 \\       
    \end{array} \right]
    \left[ \begin{array}{c}
         u\\d\\s\\ 
    \end{array} \right].
\end{align}
Here $e$ is the electric charge which is approximately $e=0.303$.
Note that this transformation is not orthogonal.

Because $\mu_f n_f = \tilde\mu_a \tilde n_a$, we must have
\begin{align}
    \mu_f & = U^\top_{fa} \tilde \mu_a & \mbox{and therefore} &&
    \tilde\mu_a & = (U^{-1})^\top_{af} \mu_f.
\end{align}
This allows us to find the form of $\kappa$ in the new basis in terms of the value in the old basis:
\begin{align}
    J^i_f & = - \kappa_{ff'} \partial_i \frac{\mu_{f'}}{T}
    \nonumber \\
    \tilde{J}^i_a & = - U_{af} \kappa_{ff'} \partial_i \frac{\mu_{f'}}{T}
    \nonumber \\
    & = - U_{af} \kappa_{ff'} U^\top_{f'b} \partial_i \frac{\tilde \mu_b}{T}
\end{align}
and therefore the transformation rule for the current-response $\kappa$ is
\begin{align}
    \label{transformkappa}
    \tilde{\kappa}_{ab} & = U_{af} \kappa_{ff'} U^\top_{f'b}.
\end{align}
When $U$ is not an orthogonal transformation, $\kappa$ also transforms in a non-orthogonal fashion, which can change the eigenvalues.
In particular, if $\kappa_{ff'} = \kappa \delta_{ff'}$ is diagonal in the quark-number basis, then in the $(B,Q,S)$ basis one would expect
\begin{align}
\label{kappaexample}
    \tilde\kappa & = \kappa UU^\top = \kappa
    \left[ \begin{array}{ccc}
    1/3 & 0 & -1/3 \\ 0 & 2e^2/3 & e/3 \\ -1/3 & e/3 & 1 \\
    \end{array} \right],
\end{align}
which, for instance, explains the nondiagonal nature and precise form of the current-response matrix found in Ref.~\cite{Fotakis:2019nbq} Eq.(56), which in fact describes a quark-flavor diagonal response.

Working instead in terms of the diffusion coefficient $D_{ff'}$, one finds that
\begin{align}
    \tilde\Xi_{ab} & = U_{af} \Xi_{ff'} U^\top_{f'b} 
    \\
    \tilde{D}_{ab} & = T^{-1} \tilde\kappa_{ac} \tilde\Xi_{cb}^{-1}
    = U_{af} D_{ff'} U^{-1}_{f'b}.
    \label{transformD}
\end{align}
This is an orthogonal transformation which preserves the eigenvalues.

%%%%%%%%%%%%%%%%%%%%%%%%%%%%%%%%%%%%%%%%%%%%%%%%%%%%%%%%%%%%%%%%%%%%%%%%%%%%%%%%%%%%%%%%%%%%%%%%%%%%%%%%%%%%%%%%%%%%%%%%%%%%%%%%%%%%%%%%%%%%%%%%%%%%%%%%%%%%%%%%%%%%%%%%%%%%%%
\section{Kinetic Theory and Flavor Diffusion}
\label{Sec:kinetic_theory}
%%%%%%%%%%%%%%%%%%%%%%%%%%%%%%%%%%%%%%%%%%%%%%%%%%%%%%%%%%%%%%%%%%%%%%%%%%%%%%%%%%%%%%%%%%%%%%%%%%%%%%%%%%%%%%%%%%%%%%%%%%%%%%%%%%%%%%%%%%%%%%%%%%%%%%%%%%%%%%%%%%%%%%%%%%%%%%

The previous section defined and set up the problem of conserved-number diffusion in general within hydrodynamics.
Now we specialize to consider QCD with $N_f$ light ($m\ll T$) flavors, and we consider a high enough temperature $T \gg \Lambda_{\mathrm{QCD}}$ such that the coupling is weak and an effective quasiparticle kinetic description is valid, meaning that our degrees of freedom are quarks, anti-quarks and gluons.

\subsection{Kinetic theory setup}
\label{sec:kinetic}

We will use the label $a$ to represent a particle species, of which there are $2N_f+1$ (quark and antiquark of each flavor and gluon).
Species $a$ has charge $q^a_f$ under conserved-number-type $f$;
specifically, $q^a_f = \delta_{af}$ for quarks, $q^a_f = -\delta_{af}$ for antiquarks, and $q^a_f = 0$ for gluons.
If we use other bases for the conserved charges, such as the baryon-number, isospin, strangeness basis, then these charges can be different.
The equilibrium distribution function is:
\begin{equation}
    f_0^a(\vec p,\vec x,t) = \frac{1}{\exp  (\beta p^0 -\beta u_i p_i -\beta\sum_f q_f^a \mu_f) \mp 1},
    \label{fo}
\end{equation}
with $\beta=1/T$ as usual and where we assume the velocity $u_i$ is small.%
\footnote{We can work in the instantaneous local rest frame at $\vec x = 0$ and $t=0$, in which case $u_i$ is small in a neighborhood and for a period of time about this event. \label{footframe}}
Here and throughout, when we write $\pm$ or $\mp$ the upper sign is for bosons (here gluons) and the lower sign is for fermions (here quarks and antiquarks).
This distribution function leads to the free-theory pressure
\begin{equation}
    P = \frac{\pi^
2T^4}{90}\left( 16 + \frac{21N_f}{2} \right) + \sum_f \frac{1}{2}T^2\mu_f^2 +\sum_f \frac{1}{4\pi^2
}\mu_f^4\, ,
    \label{pres}
\end{equation}
from which we can derive the quark-number densities and susceptibility:
\begin{align}
\label{explicitnf}
    n_f & = \frac{\partial P}{\partial \mu_f} = T^2 \mu_f + \frac{1}{\pi^2} \mu_f^3 ,
    & \Xi_{ff'} & = \left( T^2 + \frac{3}{\pi^2} \mu_f^2 \right) \delta_{ff'},
\end{align}
written in the quark-flavor basis.
The first corrections to these expressions are $\mathcal{O}(g^2)$ and the first non-diagonal corrections are $\mathcal{O}(g^4)$, and since our goal is to find the diffusion coefficient to $\mathcal{O}(g)$ corrections, there is no need to consider such corrections.
Similarly, this expression for the pressure ensures $\varepsilon = 3P$, which is actually true up to $\mathcal{O}(g^4,m^2/T^2)$ corrections, which we will also neglect.

We will write our distribution function as an expansion in gradients:
\begin{equation}
\label{fexpand}
    f^a(\vec p,\vec x,t) = f_0^a(\vec p,\vec x,t) + f_0^a(1\pm f_0^a) f_1^a(\vec p,\vec x,t) + \ldots
\end{equation}
where $f_0(1\pm f_0)f_1$ is the first nonequilibrium correction to the distribution function and will arise at linear order in gradients.
Here $f_0(1\pm f_0)$ is a normalization factor we choose to make equations take a convenient form in terms of $f_1$, and the equilibrium variables are defined such that the $f_1$-contributions to the rest-frame energy density, momentum density, and conserved-number densities vanish, as appropriate in the Landau-Lifshitz frame.
Since our goal is to find leading-order transport coefficients, it is not necessary to expand to higher orders.

The distribution function obeys a Boltzmann equation of form
\begin{align}
    \partial_t f^a +\frac{p_i}{p^0}\partial_i f^a &= -\mathcal{C}^a[f] .
    \label{BE}
\end{align}
Since the left-hand side is linear in gradients, it is sufficient to use $f\to f_0$ on that side of the equation, while expanding the collision term to linear order in $f_1$, the first order where it does not vanish.

Since we are not studying shear or bulk viscosity, we consider a system where, at time $t=0$ when we perform our analysis, the velocity is everywhere zero.
This ensures that $\dot{T} = 0$ and $\dot{\mu}_f = 0$ at time $t=0$.
However, \Eq{accel1} shows that, except for special values of $\vec\nabla T$ and $\vec\nabla \mu_f$, the acceleration is not zero.
Therefore, the first part of the LHS of \Eq{BE} is
\begin{align}
    \partial_t f^a_0 & = -f^a_0(1\pm f^a_0) \left( -\beta p_i \dot{v_i} \right)
    \nonumber \\
    & = f^a_0(1\pm f^a_0) p_i \left( - \frac{S}{(\varepsilon+P)T} \vec\nabla T
    - \sum_f \frac{n_f}{(\varepsilon+P)T} \vec\nabla \mu_f \right).
\end{align}
Using $ST = \varepsilon+P-\sum_f \mu_f n_f$, this becomes
\begin{align}
    \partial_t f^a_0 & = f^a_0(1\pm f^a_0) p_i \left( - \frac{1}{T^2} \vec\nabla T
    - \sum_f \frac{n_f}{(\varepsilon+P)} \left[ \frac{1}{T} \vec\nabla \mu_f - \frac{\mu_f}{T^2} \vec\nabla T \right] \right)
    \nonumber \\
    & = f^a_0(1\pm f^a_0) p_i \left( - \frac{1}{T^2} \vec\nabla T
    - \sum_f \frac{n_f}{(\varepsilon+P)} \vec\nabla \left(  \frac{\mu_f}{T} \right) \right).
\end{align}

The second term on the LHS of \Eq{BE} remains the usual contribution from 
\cite{Arnold:2000dr,Arnold:2003zc,Ghiglieri:2018dib}, augmented by temperature gradients:
\begin{align}
\label{eq:ideriv}
    \frac{p_i}{p^0}\partial_i f^a_0 &= f^a_0(1\pm f^a_0)p_i\frac{1}{p^0} \left( 
    + \frac{p_0}{T^2} \vec\nabla T + \sum_f q_f^a \vec\nabla \left( \frac{\mu_f}{T} \right)
    \right).
\end{align}
Combining the two terms, the $\vec\nabla T$ terms cancel and we find
\begin{align}
\label{sourcefinal}
    \partial_t f^a_0 + \frac{p_i}{p^0} \vec\nabla_i f_0^a & = f_0^a(1\pm f_0^a) p_i
    \sum_f \left( \frac{q_f^a}{p^0} - \frac{n_f}{\varepsilon+P} \right) \vec\nabla \left( \frac{\mu_f}{T} \right).
\end{align}

Consider the case that one chemical potential $\mu_f$ varies in space and the others are constant.
We can solve the general case using this result and linearity.
Using rotational invariance, one can write the departure from equilibrium as
\begin{equation}
\label{chidef}
    f_1^a(\vec p,\vec x) = \beta X^f_{i}(\vec x) \chi^a_{i,f}(\vec p) = \beta X^f_{i}(\vec x) I_{i}(\vec p) \chi^a_f(p) \,.
\end{equation}
Here $\chi^a(p)$ is a species-dependent, pure scalar function of $p$ which characterizes the departure from equilibrium, and
\begin{align}
\label{Xdef}
    X^f_{i}& \equiv \nabla_i (\mu_f/T) \\
    \label{IijDef}
    I_{i}(\vec p) & \equiv  \hat p_i = p_i/|p| \,.
\end{align}
The label $f$ on $X_i^f$ and $\chi_{i,f}$ is to remind us that this is the source and departure from equilibrium arising from gradients in the specific flavor $f$.
The normalization is explained in Ref.~\cite{Arnold:2003zc} and is chosen so that $I_{i}$ is a properly normalized projection operator.
In this notation, the LHS of the Boltzmann equation, \Eq{sourcefinal}, can be written
\begin{equation}
    \label{LHSBoltz}
    \partial_t f^a_0(\vec p,\vec x,t) + \vec v_p \cdot \frac{\partial}{\partial \vec x}
    f^a_0(\vec p,\vec x,t) = \beta X^f_{i} S^a_{i,f}\, .
\end{equation}
Here, the source term for species $a$, $S^a_{i,f}$ is
\begin{equation}
    \label{SijDef}
    S^a_{i,f}(\vec p)  \equiv  T f_0^a(1\pm f_0^a) I_{i}(\vec p)  \left( q_f^a -\frac{p_0 n_f}{\varepsilon +P}\right).
\end{equation}
Unlike in Ref.~\cite{Arnold:2000dr,Arnold:2003zc}, this source term is generally nonzero for all species, including the gluons, because it accounts for direct diffusion effects ($q^a_f$ term) and for either temperature gradients or the collective acceleration of the fluid ($p_0 n_f/(\varepsilon+P)$ term).
Using this and inserting \Eq{chidef} into the RHS, \Eq{BE} reduces to
\begin{equation}
    \beta X^f_{i} \; S^a_{i,f}(\vec p) = \CC^a[\beta X^f_{i} \, \chi_{i,f}(\vec p)]
    \quad \mbox{and therefore} \quad
    S^a_{i,f}(\vec p) = \CC^{ab} \chi^{b}_{i,f}(\vec p) ,
    \label{boltz2}
\end{equation}
where $\CC^{ab} \chi^b_{i,f}(\vec p)$ means the result of factoring $\beta X^f_{i}$ out of the collision operator.
Note that neither the source term $X^f_i$ nor the collision operator $\CC^{ab}$ is diagonal in flavor, so $\chi_f^a$ generally contains nonzero entries in species which do not carry the space-varying chemical potential.

Our goal is to determine the flux of particles of species-type $f'$ due to the departure from equilibrium:
\begin{equation}
\label{jwithS0}
    J^i_{f'} = \sum_a g_a q^a_{f'} \int \frac{d^3 p}{(2\pi)^3} \frac{p_i}{p_0}
    f^a_0(1\pm f^a_0) f^a_1(p) \,.
\end{equation}

Here $g_a$ is a degeneracy factor counting helicities and colors, which is $2\ncs=6$ for a single quark or antiquark species.
Note that the combination $q^a_{f'} \frac{p_i}{p_0}$ is exactly the same as the first term in \Eq{SijDef}.
Adding a constant multiple of $p_i$ like the second term in \Eq{SijDef} does not change the answer because $f_1^a$ is chosen such that the total momentum density carried by $f_1$ is zero: 
\begin{equation} 
\label{innerprodf1P}
\sum_a g_a \int p_i f^a_1(p)=0 .
\end{equation}
Therefore, we can alter the above expression to read
\begin{equation}
\label{jwithS}
    J_{f'}^i = \sum_a g_a \int \frac{d^3 p}{(2\pi)^3} I_i \left( q_{f'}^a - \frac{p_0 n_{f'}}{\varepsilon+P} \right)
    f_0(1\pm f_0) f_1^a(p).
\end{equation}
We introduce the shorthand $\int_p = \int \frac{d^3 p}{(2\pi)^3}$ and
define an inner product on the functional space of departures from equilibrium,
 \begin{equation}
 \label{innerprod}
     (f_1,f_2) = \beta^2 \sum_{a} g_a \int_{\vec{p}} f_1^a(\vec{p})f_2^a(\vec{p}) ,
 \end{equation}
under which the collision operator is Hermitian.
We can rewrite \Eq{jwithS} using this notation and \Eq{chidef} to obtain
\begin{equation}
\label{jftwo}
J_{f'}^j = \frac{1}{3}(S_{i,f'},\chi_{i,f}) X^f_j.
\end{equation}
Comparing with \Eq{Def:D}, we obtain
\begin{align}
    \label{kappafromS}
    \kappa_{ff'} & = \frac{1}{3} ( S_{i,f'},\chi_{i,f}).
\end{align}

\subsection{Variational formulation}
\label{sec:variation}

It remains to solve the Boltzmann equation, \Eq{boltz2}, to obtain $\chi^a_{i,f}$.

We can simultaneously solve the Boltzmann equation for a given $f$ and evaluate a column of the diffusion matrix by introducing the functional
 \begin{equation}
 \label{Qdef}
     \mathcal{Q}_f[\chi] = \left(\chi_{i,f}, S_{i,f}\right)- \frac{1}{2}\left(\chi_{i,f},\CC\chi_{i,f}\right) \,,
 \end{equation}
which can be viewed as a functional over the space of $\chi_f^a(p)$ functions.
The functional $\mathcal{Q}$ takes its maximum value when the Boltzmann equation is satisfied, since
\begin{equation}
\label{varyQ}
    \frac{\delta Q}{\delta \chi_{if}^a(p)} = S^a_{i,f}(p) - \CC^{ab} \chi^b_{i,f}(p)
\end{equation}
vanishes precisely when the Boltzmann equation, \Eq{boltz2}, is satisfied.
Furthermore, its value at this maximum,
 \begin{equation}
 \label{Qmaxval}
     \Qmax=\frac{1}{2}(\chi_{i}, S_{i})=\frac{1}{2} (\chi_{i},\CC\chi_{i}) = \frac{1}{2} ( S_{i},\CC^{-1} S_{i} ) \,,
 \end{equation} 
equals $\frac 32 \kappa_{ff}$, as we see from \Eq{kappafromS}.
The $\kappa_{f'f}$ elements can be evaluated by taking the inner product of the determined $\chi_{i,f}$ with all possible $S_{i,f'}$, and the full diffusion matrix can be found by considering each possible $\mu_f$ choice in turn.

As is known from other variational problems, one can obtain highly accurate approximate results by performing a restricted extremization within a well-chosen finite-dimensional subspace.
For this purpose, we expand the $\chi(p)$ functions into a finite basis set:
\begin{align}
\label{Ansatz}
  \chi(p) & =\sum_{m=1}^N c_m \phi^{(m)}(p) ,
  \\
  \label{LGYbasis}
        \phi^{(m)}(p) & =\frac{p^{m}T^{N-m-1}}{(p+aT)^{N-1}}, \hspace{0.3cm} m=1,...,N \,.
\end{align}
The basis choice is the same as the one introduced in 
Ref.~\cite{Arnold:2000dr}, though it was already used in Ref.~\cite{Jeon:1995zm}. The constant $a$ is somewhat arbitrary; we have checked that our results are converged in $N$ and are unchanged between $a=1$ and $a=2$.
The subspace spanned by this basis strictly increases as $N$ is increased.
In detail, then, we write the departure from equilibrium for species $a$ as:
\begin{equation}
    \chi^a_f(p) = \sum_m c_{m,a} \phi^{(m)}(p)
\end{equation}
and then extremize \Eq{Qdef} over all choices $c_{m,a}$.
To simplify the notation, we will combine the two indices $(m,a)$ into a single index $\alpha$ which runs over $(2N_f+1)N$ values (each $m$-function for each species).
In this basis, $\CC$ becomes a matrix $\CC^{\alpha\beta}$ and $\chi_{i,f}$ and $S_{i,f}$ become column vectors $\chi^\alpha$, $S^{\alpha}$.
For instance, $S^\alpha$ is found by setting one $a$-component of $\chi$ to be one $\phi^{(m)}$ function and contracting it with $S_{i,f}$,
while $\CC^{\alpha\beta}$ is found by inserting one $(a,m)$ and one $(b,m')$ combination in the $\chi$ expressions in \Eq{Calphabeta} in the next section.
This converts the problem into a linear algebra problem which is easily solved by matrix inversion.

%%%%%%%%%%%%%%%%%%%%%%%%%%%%%%%%%%%%%%%%%%%%%%%%%%%%%%%%%%%%%%%%%%%%%%%%%%%%%%%%%%%%%%%%%%%%%%%%%%%%%%%%%%%%%%%%%%%%%%%%%%%%%%%%%%%%%%%%%%%%%%%%%%%%%%%%%%%%%%%%%%%%%%%%%%%%%%%%%%%
\section{Collision Integrals at LO}
\label{sec:LOcollision}
%%%%%%%%%%%%%%%%%%%%%%%%%%%%%%%%%%%%%%%%%%%%%%%%%%%%%%%%%%%%%%%%%%%%%%%%%%%%%%%%%%%%%%%%%%%%%%%%%%%%%%%%%%%%%%%%%%%%%%%%%%%%%%%%%%%%%%%%%%%%%%%%%%%%%%%%%%%%%%%%%%%%%%%%%%%%%%%%%%%

In this section, we briefly review the leading-order collision operator.
The collision operator is largely the same as the one we recently used to study shear viscosity at finite chemical potential \cite{Danhoni:2024ewq}, which in turn is based on previous work by ourselves and others \cite{Arnold:2002zm,Ghiglieri:2018dib}.
Therefore, we will not give an exhaustive presentation, but will focus on the two important differences between the case of shear viscosity and the current case of quark-number diffusion.

Using technical developments developed by Caron-Huot \cite{CaronHuot:2008ni}, Ghiglieri \textsl{et al} developed a method to treat energy loss and transport at ``almost'' NLO
\cite{Ghiglieri:2013gia,Ghiglieri:2015ala,Ghiglieri:2015zma,Ghiglieri:2018dgf,Ghiglieri:2018dib}.
Here ``almost'' means that, in certain NLO scattering processes, we are not able to track which species absorb some excess momentum from a many-body scattering process.
For the case of shear viscosity, where momenta are averaged over $Y_{2m}$ spherical harmonics, the lost momentum is unlikely to change the result by much.
But we cannot apply this approach in the current setting, because the conservation of total momentum is important -- ensuring for instance that the subtraction in \Eq{jwithS} is correct -- and the transverse-momentum diffusion treatment in the ``almost'' NLO methodology does not correctly account for total momentum conservation.
Therefore we will not attempt an ``almost'' NLO treatment here, but will be satisfied with a leading-order one.

\subsection{Collisions: overview}
\label{subsec:coll_overview}

The leading-order collision operator encodes the contribution of tree-level $\twotwo$ scattering processes, with Hard-Loop resummed propagators in the soft-sensitive channels,
as well as collinear, effective $\onetwo$ processes resumming the effect
of splitting caused by any number of soft scatterings.
Therefore, the collision term has the form~\cite{Arnold:2002zm,Arnold:2003zc}:
\begin{equation}
    \mathcal{C}_a[f] = \mathcal{C}_a^{2\leftrightarrow 2}[f] + \mathcal{C}_a^{1\leftrightarrow 2}[f]
    \label{collop}
\end{equation}
where, in terms of the collision operator, both processes have a contribution of order $g^4T$, and a subset of $C_a^{\twotwo}[f]$
is logarithmically enhanced, $g^4T\ln(1/g)$, due to the sensitivity to the soft scale $gT$.
The main change, in comparison to shear viscosity, is that the source for departure from equilibrium $X^f_i$ and the departure $\chi^a_{i,f}$ are vector, rather than tensor, objects, so angular structures like $I_i(p) I_i(k) = \cos(\theta_{pk})$ will be given by the first Legendre polynomial.
In contrast, for shear viscosity, $X_{ij}$ was a traceless rank-2 tensor, and $I_{ij}(p) I_{ij}(k)=P_2(\cos\theta_{pk})$ was the second Legendre polynomial.
For the collinear processes, this issue does not arise, because the relevant species are all traveling in the same direction.
Therefore, the differences with respect to our previous work \cite{Danhoni:2024ewq} lie in the $\twotwo$ processes.
We will focus on discussing the $\twotwo$ terms.

\begin{figure}
    \centering
    \includegraphics[scale=0.55]{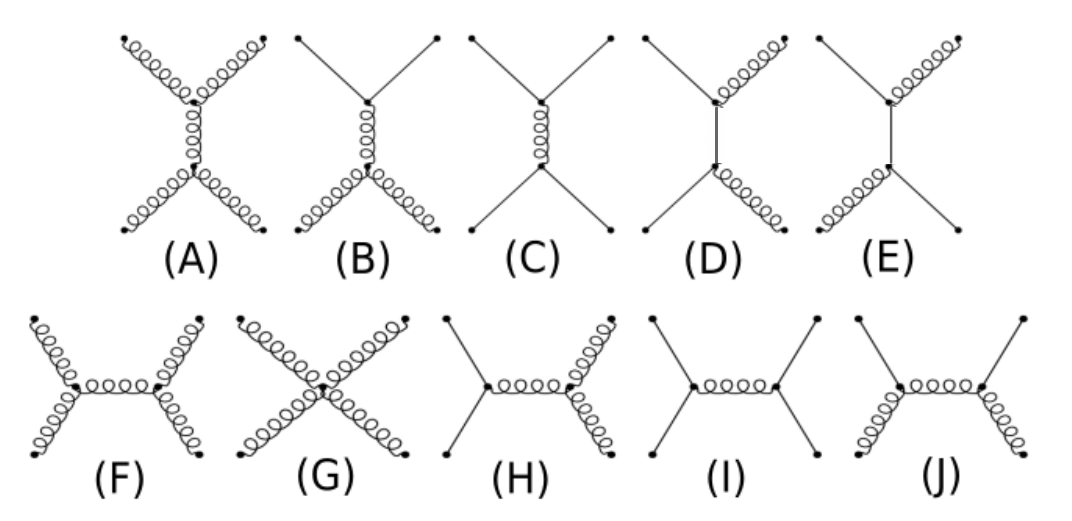}
    \caption{The diagrams relevant to leading-order scattering in QCD, showing our labeling conventions.}
    \label{diag}
\end{figure}

We begin with the matrix elements that contribute to $2 \leftrightarrow 2$ processes at leading order: these contributions are related to the diagrams shown in Fig.~\ref{diag}.
In terms of the collision operator, these contributions can be written as:
\begin{align}
    \nonumber
    \CC^a[f](\vec{p}) =\frac{1}{2} \sum_{bcd} \int_{\vec{k},\vec{p},\vec{k'}} &
    \frac{|\mathcal{M}_{abcd}(P,K,P',K')|^2}{2p^0\, 2k^0\, 2p'{}^0\, 2k'{}^0}
    (2\pi)^4 \delta^4(P+K-P'-K') \\
    \nonumber
    &\times \Big\{ f^a(\vec{p})f^b(\vec{k})[1\pm f^c(\vec{p'})][1\pm f^d(\vec{k'})] \\
    & \phantom{\times \Big\{ } {} -  f^c(\vec{p'})f^d(\vec{k'})[1\pm f^a(\vec{p})][1\pm f^b(\vec{k})]\Big\}
    \label{collop22}
\end{align}
where the incoming/outgoing momenta $\vec p,\vec k$ and $\vec p',\vec k'$ are all on shell, $p^0=p$.
With our choice \Eq{fexpand} for writing the departure from equilibrium, the first nonzero terms are those linear in $f_1$, for which the last two lines of \Eq{collop22} become
\begin{align}
\label{linearinf1}
    & f^a(\vec{p})f^b(\vec{k})[1\pm f^c(\vec{p}')][1\pm f^d(\vec{k}')] 
    -  f^c(\vec{p}')f^d(\vec{k}')[1\pm f^a(\vec{p})][1\pm f^b(\vec{k})]
    \nonumber \\
    \simeq & f_0^a(\vec p) f_0^b(\vec k)[1\pm f_0^c(p')][1\pm f_0^d(k')]
    \Big[ f^a_1(\vec p) + f_1^b(\vec k) - f_1^c(\vec p') - f_1^d(\vec k') \Big].
\end{align}
One should then substitute \Eq{chidef} to incorporate the explicit form of the departure from equilibrium.

However, what we really want is not $\CC[f]$ but its inner product with the departure from equilibrium $(\chi_i,\CC \chi_i)$ from \Eq{Qdef}.
This has the form \cite{Arnold:2000dr,Arnold:2003zc}
\begin{align}
\label{Calphabeta}
    (\chi_i,\CC \chi_i)_{\twotwo} = {} &
    \frac 18 \sum_{abcd} \int_{pkp'k'}
    \frac{|\mathcal{M}_{abcd}(P,K,P',K')|^2}{2p^0\, 2k^0\, 2p'{}^0\, 2k'{}^0}
    (2\pi)^4 \delta^4(P+K-P'-K')
    \nonumber \\ & {} \times 
    f_0^a(p) f_0^b(k)[1\pm f_0^c(p')][1\pm f_0^d(k')]
    \nonumber \\ & {} \times 
    \left( \chi_{i,f}^a(\vec p)+\chi_{i,f}^b(\vec k) - \chi_{i,f}^c(\vec p') - \chi_{i,f}^d(\vec k') \right)^2 .
\end{align}
In squaring the departure from equilibrium, one obtains terms of the form
\begin{equation}
    \chi_{i,f}^a(\vec p) \chi_{i,f}^b(\vec k) =
    \chi_f^a(p) \chi_f^b(k) I_i(\vec p) I_i(\vec k)
    = \chi_f^a(p) \chi_f^b(k) P_1(\cos \theta_{pk})
\end{equation}
and similar terms for each other pair of external momenta.
Here $P_1(\cos\theta) = \cos(\theta)$ is the first Legendre polynomial.
This is the main difference with respect to shear viscosity, where the second Legendre polynomial appears at this point.
The appearance of $P_1(\cos\theta)$ rather than $P_2(\cos\theta)$ gives rise to milder angular cancellations in the collision operator for diffusion than is the case for shear viscosity, and is the primary difference in the treatment of the collision operator.
Once this difference is accounted for, the rest of the analysis of Ref.~\cite{Danhoni:2024kgi} is unchanged, so we refer there for a discussion of the specific terms in the collision operator and their relative importance.

%%%%%%%%%%%%%%%%%%%%%%%%%%%%%%%%%%%%%%%%%%%%%%%%%%%%%%%%%%%%%%%%%%%%%%%%%%%%%%%%%%%%%%%%%%%%%%%%%%%%%%%%%%%%%%%%%%%%%%%%%%%%%%%%%%%%%%%%%%%%%%%%%%%%%%%%%%%%%%%%%%%%%%%%%%%%%%%%%%%
\subsection{The zero mode}
%\subsection{The Zero Modes of $\mathcal{C}$}
\label{Subsec:zero_modes}
%%%%%%%%%%%%%%%%%%%%%%%%%%%%%%%%%%%%%%%%%%%%%%%%%%%%%%%%%%%%%%%%%%%%%%%%%%%%%%%%%%%%%%%%%%%%%%%%%%%%%%%%%%%%%%%%%%%%%%%%%%%%%%%%%%%%%%%%%%%%%%%%%%%%%%%%%%%%%%%%%%%%%%%%%%%%%%%%%%%%%

Finding the diffusion coefficients requires inverting the collision operator $\CC$, as shown in \Eq{Qmaxval}.
This is unambiguous if $\CC$ is a positive-definite operator, as it is in the case of shear viscosity.
But in the diffusion channel, it has an exact zero mode.
This is rather easy to see in \Eq{linearinf1}.
If we consider the case $f_1^a(\vec p) \propto \vec p$ independent of the species label $a$, then the combination in brackets is $\vec p + \vec k - \vec p' - \vec k' = 0$ by energy-momentum conservation.
The same occurs in the $\onetwo$ processes, and indeed any process.
To see this, consider \Eq{fo} and allow $v_i \neq 0$ but small.
Expanding to linear order in $v_i$ and considering the correction to be part of $f_1$ rather than $f_0$ leads precisely to $f_1^a = \beta v_i p_i$.
But this shows that such an $f_1$ value actually represents an \textsl{equilibrium} situation, namely, a system with a small nonzero velocity, which should be preserved by collisions.

Let us define such a departure from equilibrium as $P_{i,f}$, namely,
$P_{i,f}$ is the departure where $\chi_{i,f} = \beta p_i$.
It is straightforward to find $P_{i,f}$ in our basis by choosing the coefficients $c_i$ in \Eq{Ansatz} such that each $\chi^a(p) = p$.
The above reasoning shows that $P_{i,f}$ is an eigenvector of the full collision operator $\CC$ with eigenvalue 0: $\CC P_{i,f} = 0$ or, in a particular basis,
$\CC^{\alpha\beta} P^\beta_{i,f} = 0$.

Because we define $f_1$ as a departure from equilibrium with vanishing net momentum (Landau-Lifshitz frame), we should discard any such departure from equilibrium.
Indeed, our definition of the source vector $S_{i,f}$ in \Eq{SijDef} is constructed to have a vanishing projection onto $P_{i,f}$:
$(S_{i,f},P_{i,f}) = 0$ according to \Eq{innerprodf1P}.
This arises in our approach because we take explicit account of the time evolution of the system's velocity.
Similarly, in \Eq{jwithS} we shifted the definition of our current to also involve $S_{i,f}$, which has zero projection against $P_{i,f}$.

Because $S_{i,f}$ is orthogonal to the zero-mode $P_{i,f}$, the presence of a zero-mode in $\CC$ is not formally problematic for us.
However, it does cause trouble numerically.
In practice, we evaluate $\CC^{\alpha \beta}$ as a matrix via numerical quadrature integration, and then invert the matrix to evaluate
$S_f^\alpha (\CC^{-1})^{\alpha\beta} S_{f'}^\beta$.
But inverting a singular matrix is problematic, especially if the matrix is only known approximately via quadrature integration.

There are two approaches to solving this problem.
One is to work in the subspace of the Hilbert space made up of functions orthogonal to the zero-mode.
Since $\CC$ is a linear and Hermitian operator, this is a well-defined procedure, and it should give the correct answers. An alternative is to shift the collision operator to lift the zero mode:
\begin{equation}
    \label{Cshift}
    \tilde{\CC}^{\alpha\beta} = \CC^{\alpha\beta} + \lambda P^\alpha P^\beta
\end{equation}
with $P^\alpha$ the zero-mode vector.
This shift makes $\tilde{\CC}$ invertible without changing its behavior in the reduced Hilbert space of vectors orthogonal to $P^\alpha$.
The value of $\lambda$ is arbitrary and should not change any results; checking that this is the case allows a systematic test on the numerics.
In practice one should choose $\lambda$ to be of order $1/(P,P)$ times a typical nonzero eigenvalue of $\CC$.
We find this approach more convenient than the approach of working in a reduced Hilbert space and it is what we use in the following.
Naturally, we check that our results are independent of $\lambda$ and that, before removing the zero-mode, $\CC^{\alpha\beta} P^\beta_{i,f} = 0$ holds to the expected precision for our numerical integration.

%%%%%%%%%%%%%%%%%%%%%%%%%%%%%%%%%%%%%%%%%%%%%%%%%%%%%%%%%%%%%%%%%%%%%%%%%%%%%%%%%%%%%%%%%%%%%%%%%%%%%%%%%%%%%%%%%%%%%%%%%%%%%%%%%%%%%%%%%%%%%%%%%%%%%%%%%%%%%%%%%%%%%%%%%%%%%%%%%%%
\section{Results}
\label{sec:results}
%%%%%%%%%%%%%%%%%%%%%%%%%%%%%%%%%%%%%%%%%%%%%%%%%%%%%%%%%%%%%%%%%%%%%%%%%%%%%%%%%%%%%%%%%%%%%%%%%%%%%%%%%%%%%%%%%%%%%%%%%%%%%%%%%%%%%%%%%%%%%%%%%%%%%%%%%%%%%%%%%%%%%%%%%%%%%%%%%%%

Since we are primarily interested in QCD close to realistically achievable temperatures and chemical potentials, we will only consider the 3-flavor theory.
Since we need temperatures well above the pseudocritical value of $T_{pc} \simeq 155$ MeV \cite{Borsanyi:2013bia,HotQCD:2014kol}, we will neglect the strange quark mass, so that the system has an SU(3) flavor symmetry in the absence of chemical potentials.
In general, we could explore all combinations of $\mu_u/T,\mu_d/T,\mu_s/T$, a 3-dimensional parameter space.
This would be difficult to sample and to visualize, so we will concentrate on three cases:
\begin{enumerate}
    \item  The case $\mu_u = \mu_d = \mu_s = \mu_B/3$ of pure baryon-number chemical potential, as a function of $\mu_B/3$;
    \item The case $\mu_u = \mu_d$ but $\mu_s = 0$, which we will call a light-baryon chemical potential;
    \item The case where $\mu_s = 0$ and $\mu_u^2+\mu_d^2$ is held fixed, but the difference $\mu_d-\mu_u$ is varied between pure light-baryon and pure down-quark chemical potential.
\end{enumerate}

\begin{figure}[tbh]
    \centering
    \includegraphics[width=0.9\linewidth]{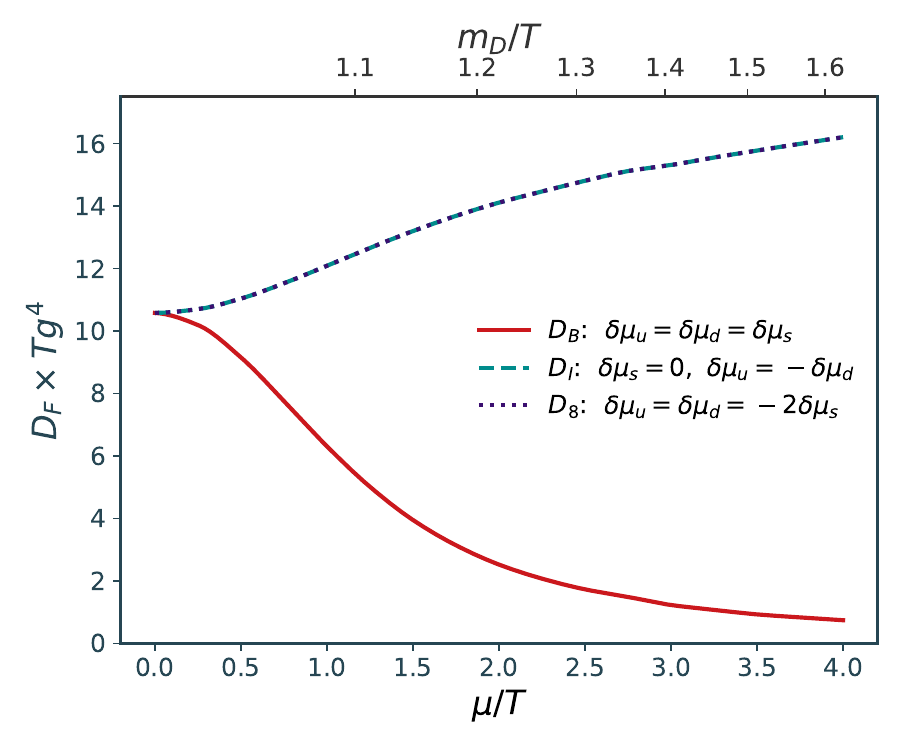}
    \caption{Diffusion eigenvalues for the diagonal basis $(q_B,q_I,q_8)$ as a function of the chemical potential of the quarks $\mu_u/T=\mu_d/T=\mu_s/T=\mu/T$.
    We keep the coupling $g$ constant, such that $m_D^2$ is modified by the increasing effective chemical potential of the system.}
    \label{fig:equal_mu}
\end{figure}

For a system with $N_f=3$ and equal $\mu$ for all flavors, the occupancies and the scattering processes between different species respect the $\text{SU}_{F}(3)$ flavor symmetry, and the diffusion matrix will therefore diagonalize if we express it in terms of the $\text{SU}_{F}(3)$-singlet baryon-number $q_B=(q_u+q_d+q_s)/3$ and $\text{SU}_{F}(3)$-adjoint combinations such as $q_I = (q_u-q_d)/2$ and $q_8 = (q_u+q_d-2q_s)/(2\sqrt{3})$.
This case is illustrated in Figure \ref{fig:equal_mu}, which shows the resulting diffusion coefficients in units of $\gs^4 T$ and displays the expected degeneracy.
Even after scaling out the $\gs^4 T$ factor, there is some residual gauge-coupling dependence arising from the Debye screening strength.
We fixed the gauge-coupling such that $\mD^2/T^2 = 1$ at $\mu=0$ but included the way that $\mD^2/T^2$ varies with $\mu$ at fixed gauge coupling.
A more realistic (larger) value of $\mD^2/T^2$ would produce a numerically larger $D \times \gs^4 T$ value, but the shapes of the curves are almost independent of this choice.
Besides the expected consequences of $\text{SU}_{F}(3)$ symmetry, we also find that all three modes are degenerate when $\mu=0$.
This effect arises because $q_1-q_2$ scattering and $q_1-\bar{q}_2$ scattering have the same leading-order cross section.
Inclusion of $\mathcal{O}(\als)$ corrections, which distinguish between these scattering processes, would lift this degeneracy.

\begin{figure}[tbh]
    \centering
    \includegraphics[width=0.9\linewidth]{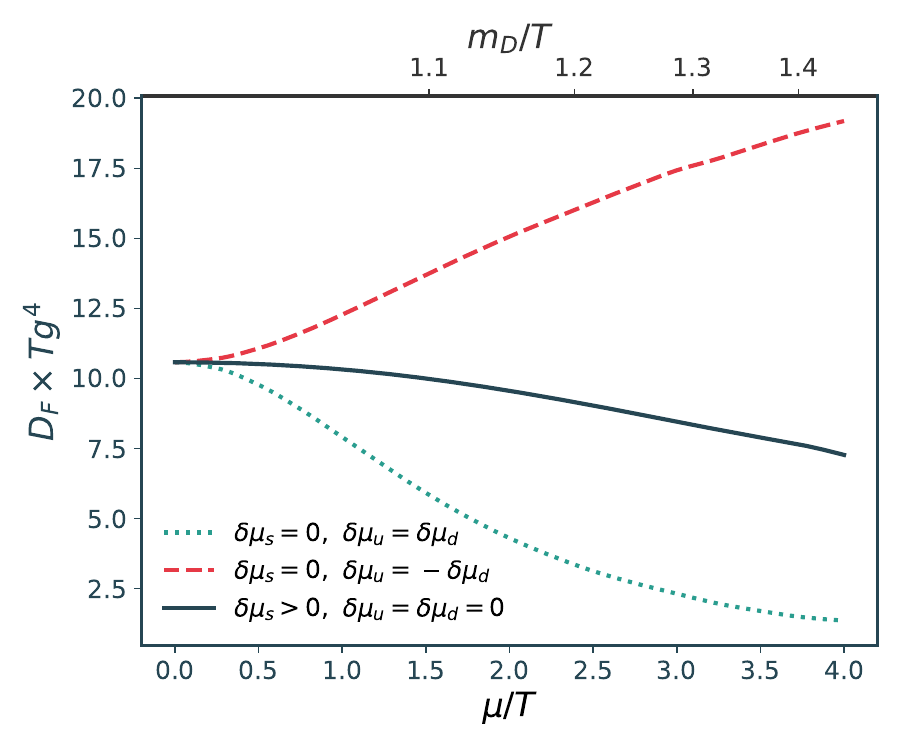}
    \caption{ Diffusion eigen values for the diagonal basis $(q_L,q_I,q_s)$ as a function of the chemical potential of the quarks $\mu_u/T=\mu_d/T=\mu/T$, and $\mu_s/T=0$. We keep the coupling $g$ constant, such that $m_D^2$ is modified by the increasing effective chemical potential of the system. }
    \label{fig:diff_mu}
\end{figure}

Next consider the case where $\mu_u = \mu_d$ but $\mu_s = 0$.
In contrast to the previous case, this combination breaks $\text{SU}_{\text{F}}(3)$ flavor symmetry down to an $\text{SU}_I(2)$ (isospin) subspace.
Furthermore, there is an approximate $\mathcal{Z}_2$ symmetry.
At the LO level, we have used in the matrix elements in Section \ref{sec:LOcollision}, the scattering matrix elements for $s$-quarks and for $\bar{s}$ antiquarks are the same, and the system is symmetric when we exchange $s \leftrightarrow \bar{s}$.
A space-varying $s$-quark chemical potential is odd under this $Z_2$ while the other combinations are even, so the diffusion matrix is diagonal in the $q_L=(q_u+q_d)/2$, $q_I=(q_u-q_d)/2$, $q_s$ basis.

Now let us look at the shapes of the curves in more detail.
Focusing on the case with $\mu_s=0$ and three independent curves, we can understand the features as follows.
\begin{itemize}
    \item 
    The diffusion coefficient for strangeness decreases moderately at increasing $\mu/T$.
    This is because larger $\mu/T$ represents a denser plasma with more particles to scatter against, leading to a shorter mean free path.
    \item 
    Isospin is carried by up and down quarks and their antiquarks.
    The particles responsible for carrying isospin are typical thermal particles when $\mu/T$ is small, but for larger $\mu/T$ the current is dominated by particles over antiparticles, and small momenta are suppressed by Pauli blocking.
    The relevant momentum moves to larger values, roughly $p \sim \sqrt{T^2+\mu^2}$, which are more rigid and require more scatterings to change direction.
    Therefore, even though they are moving through a denser plasma with more scattering partners, they have a longer mean free path to change direction, leading to a larger diffusion coefficient.
    \item 
    The case of (light) baryon number is more complex.
    When the temperature is uniform, a gradient in $\mu$ leads to a flow of particles, but for large chemical potentials most of this flow should be interpreted as fluid acceleration, and the induced \textsl{non-equilibrium} current is small.
    This leads to the subtraction we saw in \Eq{SijDef}, which in turn yields a small diffusion coefficient.
    Also note in this case that one \textsl{cannot} interpret the diffusion coefficient as a mean free path, and both terms in \Eq{Jshifted} are relevant.
    \item
    As one approaches $\mu=0$, the curves not only converge; they also approach with vanishing slope.
    This is because the diffusion coefficients are even under $\mu \to -\mu$, so at small $\mu$ they are really functions of $\mu^2$.
\end{itemize}

\begin{figure}
    \centering
    \includegraphics[width=0.8\linewidth]{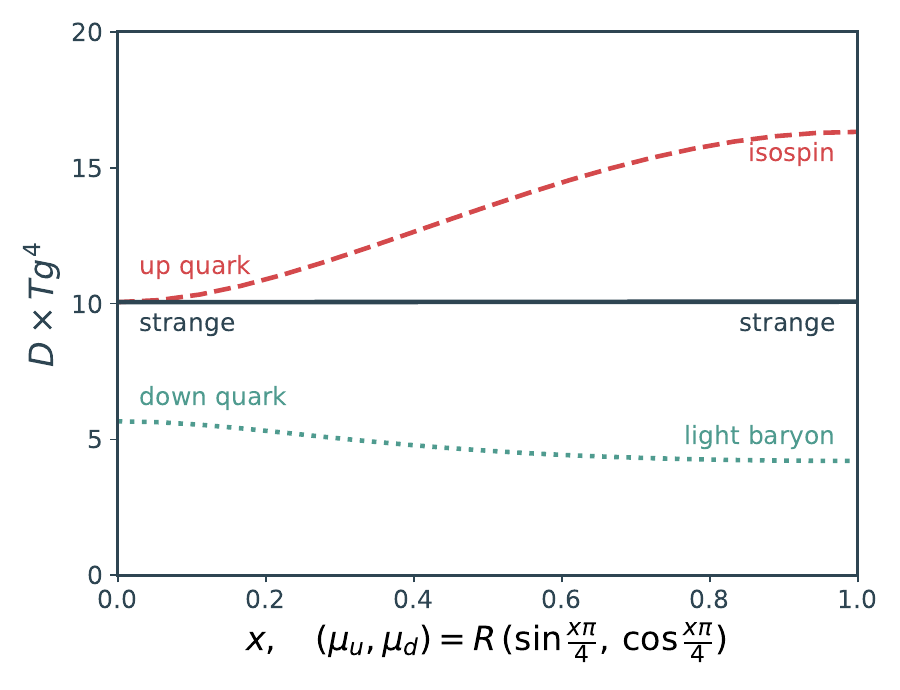}
    \caption{Eigenvalues of the flavor diffusion matrix $D=\kappa\,\Xi^{-1}$, in units of $1/(g^4T)$,
along the arc $\mu_u=R\cos\theta$, $\mu_d=R\sin\theta$, $\mu_s=0$, $R=3T$, with
$x=(90^\circ-\theta)/45^\circ$: $x=0$ contains only down quarks, $x=1$ has $\mu_u=\mu_d$.
Each curve is labeled by its eigenvector at both ends. The slow mode is the light-baryon mode at
$x=1$ and the down-quark mode at $x=0$. The fast mode is isospin at $x=1$ and the up-quark mode
at $x=0$. The third mode is the strange mode, which decouples for $\mu_s=0$. $m_D$ is constant
along the arc. All diagrams are included.}
\label{fig:arc}
\end{figure}

As a final case, we investigate what happens when the chemical potentials break $\text{SU}_F(3)$ completely.
This is the realistic case for the quark-gluon plasma created in heavy ion collisions, since heavy nuclei are not isospin symmetric.
To examine this case, we keep $\mu_s = 0$ and hold the sum of the squares of the two light quark chemical potentials,
$(\mu_u^2+\mu_d^2)/T^2$, fixed while varying $\mu_u/\mu_d$ from 1 down to 0.
By holding the sum of squares fixed, we keep the Debye screening scale and the (approximate) number of available scatterers fixed.
Then changes in the diffusion eigenvalues reflect how the density is shared among the flavors,
rather than a change in the overall scattering rate. Figure~\ref{fig:arc} shows the three eigenvalues of $D_{ff'}$ along this arc, parametrized by
$x=(90^\circ-\theta)/45^\circ$ with $\mu_u=R\cos\theta$, $\mu_d=R\sin\theta$, $R=3T$:
$x=1$ is the light-baryon case and $x=0$ contains only down quarks. Since $\mu_s=0$ throughout, the $s\leftrightarrow\bar s$ symmetry discussed above still holds and strangeness remains an eigenvector.
At $x=0$ the same argument applies to the up quarks, since $\mu_u=0$; moreover, up and strange quarks are then interchangeable, so the up-quark and strange eigenvalues coincide there.
In between, the two light modes are mixtures of up and down quark number.
The slow mode follows the net density: it is light-baryon number at $x=1$ and down-quark number at $x=0$,
and it is small for the same reason as the light-baryon coefficient in Fig.~\ref{fig:diff_mu}:
a gradient in the dominant charge mostly accelerates the fluid.
The fast mode is the remaining combination, isospin at $x=1$ and up-quark number at $x=0$.
We also looked at the gluon content as a proxy for the role of acceleration and momentum-balance in these modes.
We find that the fast mode contains no gluons at the endpoints but it does contain a nonzero but small admixture in the middle, indicating that momentum conservation plays a large role in the slow mode and a minor role in the fast mode.

\begin{figure}
    \centering
    \includegraphics[width=0.8\linewidth]{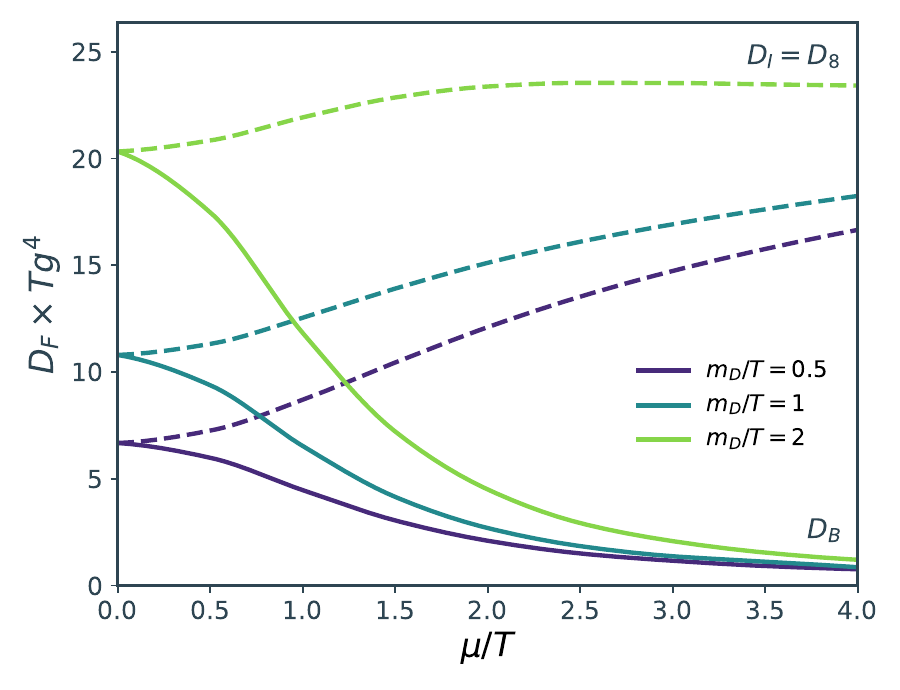}
    \caption{Diffusion constants against $\mu/T$ for $\mu_u=\mu_d=\mu_s=\mu$, for $m_{D0}/T=0.5,\,1,\,2$
(colors), where $m_D^2=\,T^2+\sum_f\mu_f^2/3\pi^2$. Solid lines show baryon number
($\delta\mu_u=\delta\mu_d=\delta\mu_s$). Dashed lines show isospin ($\delta\mu_u=-\delta\mu_d$) and
hypercharge ($\delta\mu_u=\delta\mu_d=-\delta\mu_s/2$), which are degenerate in this background.
All diagrams are included.}
\label{fig:md}
\end{figure}
Fig.~\ref{fig:md} shows how these results depend on the Debye mass, varying $\mD/T$ at $\mu=0$.
At small $\mu$ the diffusion coefficients strongly depend on this choice, since a larger screening mass removes more of the soft scattering of the small-angle.
This sensitivity is observed as $\mu$ grows, so the increase in $D_I=D_8$ with $\mu$ is much stronger for small $\mD$ than for large $\mD$.
$D_B$ is strongly suppressed in every case.
However, the ratio $D_I/D_B$ is almost independent of $\mD$, which shows that the diffusion coefficient ratios are considerably more robust than the individual values, as anticipated in the introduction.

%%%%%%%%%%%%%%%%%%%%%%%%%%%%%%%%%%%%%%%%%%%%%%%%%%%%%%%%%%%%%%%%%%%%%%%%%%%%%%%%%%%%%%%%%%%%%%%%%%%%%%%%%%%%%%%%%%%%%%%%%%%%%%%%%%%%%%%%%%%%%%%%%%%%%%%%%%%%%%%%%%%%%%%%%%%%%%%%%%%
\section{Discussion and Summary}
\label{Sec:conclusions}
%%%%%%%%%%%%%%%%%%%%%%%%%%%%%%%%%%%%%%%%%%%%%%%%%%%%%%%%%%%%%%%%%%%%%%%%%%%%%%%%%%%%%%%%%%%%%%%%%%%%%%%%%%%%%%%%%%%%%%%%%%%%%%%%%%%%%%%%%%%%%%%%%%%%%%%%%%%%%%%%%%%%%%%%%%%%%%%%%%%

We have presented the first complete leading-order weak-coupling calculation of quark-number diffusion in hot QCD with large chemical potentials. The diffusion coefficients form a matrix, which, in the case of a pure baryon or light-baryon (up and down) chemical potential, can be diagonalized using flavor symmetry arguments. The collision operator contains an exact zero mode, related to momentum conservation, which must be handled with care and has more complex implications at finite chemical potential than in the small-chemical-potential case.
It is important to carefully include plasma acceleration and temperature gradients, as these play an important role in setting the diffusion coefficient along the direction where the system density varies at fixed temperature.
Because of this effect, one diffusion coefficient lies significantly below the others, which have a smaller splitting and remain fairly close to their values at small chemical potential. When isospin is broken at fixed $\mu_u^2+\mu_d^2$, the same pattern persists: the slow mode follows the net density, from light-baryon number to down-quark number, while strangeness remains an eigenvector as long as $\mu_s=0$.
These features are largely insensitive to the value of the Debye mass.

We considered leading-order scattering processes, because the current technology for including next-to-leading order processes \cite{Ghiglieri:2018dib} cannot account for momentum conservation.
But for the cases of pure baryon and pure light-baryon chemical potentials, momentum conservation only mattered in one of the heavy quark eigenvalues.
If we were primarily interested in the other eigenvalues (eg, isospin and strangeness for the light-baryon case) then these techniques could again be applied and would in fact provide complete, not ``almost,'' NLO precision.
This might be an interesting direction for future work.

\section*{Acknowledgments}

The authors acknowledge the support by the Deutsche Forschungsgemeinschaft (DFG, German Research Foundation) through the CRC-TR 211 'Strong-interaction matter under extreme conditions'– project number 315477589 – TRR 211. This research was
partly supported by the US-DOE Nuclear Science Grant No. DE-SC0023861 and by
the National Science Foundation (NSF) within the framework of the MUSES collaboration, under grant number
OAC-2103680. Any opinions, findings, and conclusions
or recommendations expressed in this material are those
of the authors and do not necessarily reflect the views of the National Science Foundation. I. D. also acknowledges the use of Claude (Anthropic) as a coding assistant for debugging the numerical implementation, constructing internal consistency checks. All results were verified by the authors, who take full responsibility for the content of this work.

\bibliographystyle{unsrt}
\bibliography{refs2}

@article{PHENIX:2004vcz,
    author = "Adcox, K. and others",
    collaboration = "PHENIX",
    title = "{Formation of dense partonic matter in relativistic nucleus-nucleus collisions at RHIC: Experimental evaluation by the PHENIX collaboration}",
    eprint = "nucl-ex/0410003",
    archivePrefix = "arXiv",
    doi = "10.1016/j.nuclphysa.2005.03.086",
    journal = "Nucl. Phys. A",
    volume = "757",
    pages = "184--283",
    year = "2005"
}

@article{STAR:2005gfr,
    author = "Adams, John and others",
    collaboration = "STAR",
    title = "{Experimental and theoretical challenges in the search for the quark gluon plasma: The STAR Collaboration's critical assessment of the evidence from RHIC collisions}",
    eprint = "nucl-ex/0501009",
    archivePrefix = "arXiv",
    doi = "10.1016/j.nuclphysa.2005.03.085",
    journal = "Nucl. Phys. A",
    volume = "757",
    pages = "102--183",
    year = "2005"
}

@article{ALICE:2010suc,
    author = "Aamodt, K and others",
    collaboration = "ALICE",
    title = "{Elliptic flow of charged particles in Pb-Pb collisions at 2.76 TeV}",
    eprint = "1011.3914",
    archivePrefix = "arXiv",
    primaryClass = "nucl-ex",
    reportNumber = "CERN-PH-EP-2010-059",
    doi = "10.1103/PhysRevLett.105.252302",
    journal = "Phys. Rev. Lett.",
    volume = "105",
    pages = "252302",
    year = "2010"
}

@article{Heinz:2013th,
    author = "Heinz, Ulrich and Snellings, Raimond",
    title = "{Collective flow and viscosity in relativistic heavy-ion collisions}",
    eprint = "1301.2826",
    archivePrefix = "arXiv",
    primaryClass = "nucl-th",
    doi = "10.1146/annurev-nucl-102212-170540",
    journal = "Ann. Rev. Nucl. Part. Sci.",
    volume = "63",
    pages = "123--151",
    year = "2013"
}

@article{Luzum:2013yya,
    author = "Luzum, Matthew and Petersen, Hannah",
    title = "{Initial State Fluctuations and Final State Correlations in Relativistic Heavy-Ion Collisions}",
    eprint = "1312.5503",
    archivePrefix = "arXiv",
    primaryClass = "nucl-th",
    doi = "10.1088/0954-3899/41/6/063102",
    journal = "J. Phys. G",
    volume = "41",
    pages = "063102",
    year = "2014"
}

@article{JETSCAPE:2020mzn,
    author = "Everett, D. and others",
    collaboration = "JETSCAPE",
    title = "{Multisystem Bayesian constraints on the transport coefficients of QCD matter}",
    eprint = "2011.01430",
    archivePrefix = "arXiv",
    primaryClass = "hep-ph",
    doi = "10.1103/PhysRevC.103.054904",
    journal = "Phys. Rev. C",
    volume = "103",
    number = "5",
    pages = "054904",
    year = "2021"
}

@article{Gale:2013da,
  author = {Gale, Charles and Jeon, Sangyong and Schenke, Bjorn},
  title = {Hydrodynamic modeling of heavy-ion collisions},
  journal = {Int. J. Mod. Phys. A},
  volume = {28},
  pages = {1340011},
  year = {2013},
  eprint = {1301.5893},
  archivePrefix = {arXiv},
  primaryClass = {nucl-th},
  doi = {10.1142/S0217751X13400113}
}

@article{Stephanov:2004wx,
    author = "Stephanov, Mikhail A.",
    editor = "Muller, Berndt and Tan, C. I.",
    title = "{QCD Phase Diagram and the Critical Point}",
    eprint = "hep-ph/0402115",
    archivePrefix = "arXiv",
    doi = "10.1143/PTPS.153.139",
    journal = "Prog. Theor. Phys. Suppl.",
    volume = "153",
    pages = "139--156",
    year = "2004"
}

@article{Stephanov:2008qz,
    author = "Stephanov, M. A.",
    title = "{Non-Gaussian fluctuations near the QCD critical point}",
    eprint = "0809.3450",
    archivePrefix = "arXiv",
    primaryClass = "hep-ph",
    doi = "10.1103/PhysRevLett.102.032301",
    journal = "Phys. Rev. Lett.",
    volume = "102",
    pages = "032301",
    year = "2009"
}

@article{Monnai:2012jc,
  author = {Monnai, Akihiko},
  title = {Thermal dilepton production from dissipative QCD matter},
  journal = {Phys. Rev. C},
  volume = {86},
  pages = {014908},
  year = {2012},
  eprint = {1204.4713},
  archivePrefix = {arXiv},
  primaryClass = {nucl-th},
  doi = {10.1103/PhysRevC.86.014908}
}

@article{Monnai:2026fkp,
    author = {Monnai, Akihiko and Pihan, Gr{\'e}goire and Schenke, Bj{\"o}rn and Shen, Chun},
    title = "{Signatures of QCD conductivities in heavy-ion collisions}",
    eprint = "2601.12384",
    archivePrefix = "arXiv",
    primaryClass = "nucl-th",
    doi = "10.1103/tbxt-j97w",
    journal = "Phys. Rev. C",
    volume = "113",
    number = "5",
    pages = "054905",
    year = "2026"
}

@article{Pala:2025qoa,
    author = "Pala, Kevin P. and others",
    title = "{NuclearConfectionery: Multi-stage Simulation Framework for Modeling Relativistic Heavy-ion Collisions}",
    journal = " ",
    eprint = "2511.22852",
    archivePrefix = "arXiv",
    primaryClass = "nucl-th",
    month = "11",
    year = "2025"
}

@article{STAR:2014egu,
    author = "Adamczyk, L. and others",
    collaboration = "STAR",
    title = "{Beam energy dependence of moments of the net-charge multiplicity distributions in Au+Au collisions at RHIC}",
    eprint = "1402.1558",
    archivePrefix = "arXiv",
    primaryClass = "nucl-ex",
    doi = "10.1103/PhysRevLett.113.092301",
    journal = "Phys. Rev. Lett.",
    volume = "113",
    pages = "092301",
    year = "2014"
}

@article{HADES:2019auv,
    author = "Adamczewski-Musch, J. and others",
    collaboration = "HADES",
    title = "{Probing dense baryon-rich matter with virtual photons}",
    doi = "10.1038/s41567-019-0583-8",
    journal = "Nature Phys.",
    volume = "15",
    number = "10",
    pages = "1040--1045",
    year = "2019"
}

@article{Friese:2006dj,
    author = "Friese, V.",
    editor = "Csorgo, T. and Levai, P. and David, G. and Papp, G.",
    title = "{The CBM experiment at GSI/FAIR}",
    doi = "10.1016/j.nuclphysa.2006.06.018",
    journal = "Nucl. Phys. A",
    volume = "774",
    pages = "377--386",
    year = "2006"
}

@article{Danhoni:2024kgi,
    author = "Danhoni, Isabella and Martin, Jordi Salinas San and Noronha-Hostler, Jacquelyn",
    title = "{Shear viscosity from perturbative quantum chromodynamics to the hadron resonance gas at finite baryon, strangeness, and electric charge densities}",
    eprint = "2406.04968",
    archivePrefix = "arXiv",
    primaryClass = "hep-ph",
    doi = "10.1103/gckr-c2yg",
    journal = "Phys. Rev. D",
    volume = "111",
    number = "11",
    pages = "116006",
    year = "2025"
}

@article{Ghiglieri:2018dib,
    author = "Ghiglieri, Jacopo and Moore, Guy D. and Teaney, Derek",
    title = "{QCD Shear Viscosity at (almost) NLO}",
    eprint = "1802.09535",
    archivePrefix = "arXiv",
    primaryClass = "hep-ph",
    reportNumber = "CERN-TH-2018-009",
    doi = "10.1007/JHEP03(2018)179",
    journal = "JHEP",
    volume = "03",
    pages = "179",
    year = "2018"
}

@article{Arnold:2000dr,
    author = "Arnold, Peter Brockway and Moore, Guy D. and Yaffe, Laurence G.",
    title = "{Transport coefficients in high temperature gauge theories. 1. Leading log results}",
    eprint = "hep-ph/0010177",
    archivePrefix = "arXiv",
    reportNumber = "UW-PT-00-15",
    doi = "10.1088/1126-6708/2000/11/001",
    journal = "JHEP",
    volume = "11",
    pages = "001",
    year = "2000"
}

@article{Arnold:2003zc,
    author = "Arnold, Peter Brockway and Moore, Guy D and Yaffe, Laurence G.",
    title = "{Transport coefficients in high temperature gauge theories. 2. Beyond leading log}",
    eprint = "hep-ph/0302165",
    archivePrefix = "arXiv",
    doi = "10.1088/1126-6708/2003/05/051",
    journal = "JHEP",
    volume = "05",
    pages = "051",
    year = "2003"
}

@article{Arnold:2002zm,
    author = "Arnold, Peter Brockway and Moore, Guy D. and Yaffe, Laurence G.",
    title = "{Effective kinetic theory for high temperature gauge theories}",
    eprint = "hep-ph/0209353",
    archivePrefix = "arXiv",
    doi = "10.1088/1126-6708/2003/01/030",
    journal = "JHEP",
    volume = "01",
    pages = "030",
    year = "2003"
}

@article{CaronHuot:2008ni,
    author = "Caron-Huot, Simon",
    title = "{O(g) plasma effects in jet quenching}",
    eprint = "0811.1603",
    archivePrefix = "arXiv",
    primaryClass = "hep-ph",
    doi = "10.1103/PhysRevD.79.065039",
    journal = "Phys. Rev. D",
    volume = "79",
    pages = "065039",
    year = "2009"
}

@article{Ghiglieri:2015zma,
    author = "Ghiglieri, Jacopo and Teaney, Derek",
    editor = "Wang, Xin-Nian",
    title = "{Parton energy loss and momentum broadening at NLO in high temperature QCD plasmas}",
    eprint = "1502.03730",
    archivePrefix = "arXiv",
    primaryClass = "hep-ph",
    doi = "10.1142/S0218301315300131",
    journal = "Int. J. Mod. Phys. E",
    volume = "24",
    number = "11",
    pages = "1530013",
    year = "2015"
}

@article{Ghiglieri:2015ala,
    author = "Ghiglieri, Jacopo and Moore, Guy D. and Teaney, Derek",
    title = "{Jet-Medium Interactions at NLO in a Weakly-Coupled Quark-Gluon Plasma}",
    eprint = "1509.07773",
    archivePrefix = "arXiv",
    primaryClass = "hep-ph",
    doi = "10.1007/JHEP03(2016)095",
    journal = "JHEP",
    volume = "03",
    pages = "095",
    year = "2016"
}

@article{Ghiglieri:2013gia,
    author = "Ghiglieri, Jacopo and Hong, Juhee and Kurkela, Aleksi and Lu, Egang and Moore, Guy D. and Teaney, Derek",
    title = "{Next-to-leading order thermal photon production in a weakly coupled quark-gluon plasma}",
    eprint = "1302.5970",
    archivePrefix = "arXiv",
    primaryClass = "hep-ph",
    doi = "10.1007/JHEP05(2013)010",
    journal = "JHEP",
    volume = "05",
    pages = "010",
    year = "2013"
}

@article{Jeon:1995zm,
    author = "Jeon, Sangyong and Yaffe, Laurence G.",
    title = "{From quantum field theory to hydrodynamics: Transport coefficients and effective kinetic theory}",
    eprint = "hep-ph/9512263",
    archivePrefix = "arXiv",
    reportNumber = "UW-PT-95-09",
    doi = "10.1103/PhysRevD.53.5799",
    journal = "Phys. Rev. D",
    volume = "53",
    pages = "5799--5809",
    year = "1996"
}

@inbook{Teaney:2009qa,
    author = "Teaney, Derek A.",
    title = "{Viscous Hydrodynamics and the Quark Gluon Plasma}",
    booktitle = "{Quark-gluon plasma 4}",
    eprint = "0905.2433",
    archivePrefix = "arXiv",
    primaryClass = "nucl-th",
    doi = "10.1142/9789814293297_0004",
    pages = "207--266",
    publisher = "World Scientific",
    year = "2010"
}

@article{Schafer:2009dj,
    author = {Sch{\"a}fer, Thomas and Teaney, Derek},
    title = "{Nearly Perfect Fluidity: From Cold Atomic Gases to Hot Quark Gluon Plasmas}",
    eprint = "0904.3107",
    archivePrefix = "arXiv",
    primaryClass = "hep-ph",
    doi = "10.1088/0034-4885/72/12/126001",
    journal = "Rept. Prog. Phys.",
    volume = "72",
    pages = "126001",
    year = "2009"
}

@article{Jaiswal:2016hex,
    author = "Jaiswal, Amaresh and Roy, Victor",
    title = "{Relativistic hydrodynamics in heavy-ion collisions: general aspects and recent developments}",
    eprint = "1605.08694",
    archivePrefix = "arXiv",
    primaryClass = "nucl-th",
    doi = "10.1155/2016/9623034",
    journal = "Adv. High Energy Phys.",
    volume = "2016",
    pages = "9623034",
    year = "2016"
}

@article{Ghiglieri:2018dgf,
    author = "Ghiglieri, Jacopo and Moore, Guy D. and Teaney, Derek",
    title = "{Second-order Hydrodynamics in Next-to-Leading-Order QCD}",
    eprint = "1805.02663",
    archivePrefix = "arXiv",
    primaryClass = "hep-ph",
    reportNumber = "CERN-TH-2018-079",
    doi = "10.1103/PhysRevLett.121.052302",
    journal = "Phys. Rev. Lett.",
    volume = "121",
    number = "5",
    pages = "052302",
    year = "2018"
}

@article{Danhoni:2024ewq,
    author = "Danhoni, Isabella and Moore, Guy D.",
    title = "{Hot and dense QCD shear viscosity at (almost) NLO}",
    eprint = "2408.00524",
    archivePrefix = "arXiv",
    primaryClass = "hep-ph",
    doi = "10.1007/JHEP09(2024)075",
    journal = "JHEP",
    volume = "09",
    pages = "075",
    year = "2024"
}

@article{Greif:2017byw,
    author = "Greif, Moritz and Fotakis, Jan A. and Denicol, Gabriel S. and Greiner, Carsten",
    title = "{Diffusion of conserved charges in relativistic heavy ion collisions}",
    eprint = "1711.08680",
    archivePrefix = "arXiv",
    primaryClass = "hep-ph",
    doi = "10.1103/PhysRevLett.120.242301",
    journal = "Phys. Rev. Lett.",
    volume = "120",
    number = "24",
    pages = "242301",
    year = "2018"
}

@article{Fotakis:2019nbq,
    author = "Fotakis, Jan A. and Greif, Moritz and Greiner, Carsten and Denicol, Gabriel S. and Niemi, Harri",
    title = "{Diffusion processes involving multiple conserved charges: A study from kinetic theory and implications to the fluid-dynamical modeling of heavy ion collisions}",
    eprint = "1912.09103",
    archivePrefix = "arXiv",
    primaryClass = "hep-ph",
    doi = "10.1103/PhysRevD.101.076007",
    journal = "Phys. Rev. D",
    volume = "101",
    number = "7",
    pages = "076007",
    year = "2020"
}

@article{Rose:2020sjv,
    author = "Rose, Jean-Bernard and Greif, Moritz and Hammelmann, Jan and Fotakis, Jan A. and Denicol, Gabriel S. and Elfner, Hannah and Greiner, Carsten",
    title = "{Cross-conductivity: novel transport coefficients to constrain the hadronic degrees of freedom of nuclear matter}",
    eprint = "2001.10606",
    archivePrefix = "arXiv",
    primaryClass = "nucl-th",
    doi = "10.1103/PhysRevD.101.114028",
    journal = "Phys. Rev. D",
    volume = "101",
    number = "11",
    pages = "114028",
    year = "2020"
}

@article{Borsanyi:2013bia,
    author = "Borsanyi, Szabocls and Fodor, Zoltan and Hoelbling, Christian and Katz, Sandor D. and Krieg, Stefan and Szabo, Kalman K.",
    title = "{Full result for the QCD equation of state with 2+1 flavors}",
    eprint = "1309.5258",
    archivePrefix = "arXiv",
    primaryClass = "hep-lat",
    doi = "10.1016/j.physletb.2014.01.007",
    journal = "Phys. Lett. B",
    volume = "730",
    pages = "99--104",
    year = "2014"
}

@article{HotQCD:2014kol,
    author = "Bazavov, A. and others",
    collaboration = "HotQCD",
    title = "{Equation of state in ( 2+1 )-flavor QCD}",
    eprint = "1407.6387",
    archivePrefix = "arXiv",
    primaryClass = "hep-lat",
    reportNumber = "BNL-105928-2014-JA",
    doi = "10.1103/PhysRevD.90.094503",
    journal = "Phys. Rev. D",
    volume = "90",
    pages = "094503",
    year = "2014"
}

@article{Herzog:2006gh,
    author = "Herzog, C. P. and Karch, A. and Kovtun, P. and Kozcaz, C. and Yaffe, L. G.",
    title = "{Energy loss of a heavy quark moving through N=4 supersymmetric Yang-Mills plasma}",
    eprint = "hep-th/0605158",
    archivePrefix = "arXiv",
    reportNumber = "NSF-KITP-06-36",
    doi = "10.1088/1126-6708/2006/07/013",
    journal = "JHEP",
    volume = "07",
    pages = "013",
    year = "2006"
}

@article{Casalderrey-Solana:2006fio,
    author = "Casalderrey-Solana, Jorge and Teaney, Derek",
    title = "{Heavy quark diffusion in strongly coupled N=4 Yang-Mills}",
    eprint = "hep-ph/0605199",
    archivePrefix = "arXiv",
    doi = "10.1103/PhysRevD.74.085012",
    journal = "Phys. Rev. D",
    volume = "74",
    pages = "085012",
    year = "2006"
}

@article{Policastro:2002se,
    author = "Policastro, Giuseppe and Son, Dam T. and Starinets, Andrei O.",
    title = "{From AdS / CFT correspondence to hydrodynamics}",
    eprint = "hep-th/0205052",
    archivePrefix = "arXiv",
    reportNumber = "INT-PUB-02-32",
    doi = "10.1088/1126-6708/2002/09/043",
    journal = "JHEP",
    volume = "09",
    pages = "043",
    year = "2002"
}

@article{Kontoudi:2012mu,
    author = "Kontoudi, Konstantina and Policastro, Giuseppe",
    title = "{Diffusion constant of supercharge density in N=4 SYM at finite chemical potential}",
    eprint = "1206.2067",
    archivePrefix = "arXiv",
    primaryClass = "hep-th",
    doi = "10.1007/JHEP11(2012)044",
    journal = "JHEP",
    volume = "11",
    pages = "044",
    year = "2012"
}
\end{document}